\documentclass[cameraready]{Interspeech}
\title{VāṇīSetu: A Human-AI Collaborative Framework for Scalable Conversational Speech Corpus Creation in Low-Resource Settings}

\author[affiliation={1}]{Rishabh}{Kumar}
\author[affiliation={1}]{Dhruv}{Kudale}
\author[affiliation={2\dagger}]{Chriss Philip}{Saji}
\author[affiliation={3\dagger}]{\\Abhinav}{Painuli}
\author[affiliation={4}]{John}{Nirmal}
\author[affiliation={1}]{Ganesh}{Ramakrishnan}

\address{
    $^1$ IIT Bombay,  
    $^2$ UST,
    $^3$ University of Delhi,
    $^4$ BharatGen
}

\email{krrishabh@cse.iitb.ac.in, ganesh@cse.iitb.ac.in}


\usepackage{comment}

\usepackage{subdef}
\usepackage{amssymb}

\newcommand\blfootnote[1]{%
  \begingroup
  \renewcommand\thefootnote{}\footnote{#1}%
  \addtocounter{footnote}{-1}%
  \endgroup
}

\begin{document}

\maketitle

\begin{abstract}
    We present \textbf{VāṇīSetu}, a human-AI collaborative framework for constructing high-quality speech corpora in low-resource languages. As a case study, we apply VāṇīSetu to create \textbf{KrishiVāṇī}, a Hindi dataset of agricultural speech. VāṇīSetu integrates automatic speech recognition (ASR), lightweight and large language model-based post-correction, and structured, multi-stage human validation implemented through an enhanced annotation tool, \textbf{Vāgyojaka}. Our key technical contribution is a role-separated, incentive-linked validation architecture (Annotator $\rightarrow$ Validator $\rightarrow$ Verifier) with threshold-gated quality control, which, to our knowledge, has not been previously deployed for low-resource Indic conversational speech corpus creation. In a controlled annotation study, we show that mT5-based post-correction yields a 61.1\% reduction in annotation effort, while preserving transcript fidelity. We further show that smaller fine-tuned LMs, outperform larger LLMs for in-domain correction.
\end{abstract}

\section{Introduction}

In multilingual, low-literacy settings such as rural India, speech is often the most accessible interface for information access and assistance \cite{deshmukh2024user}. However, robust speech technology remains difficult to deploy, not only due to modeling limitations, but also because usable, domain-specific, real-world datasets are scarce \cite{adiga2021automatic,javed2024indicvoices}. Despite progress in high-resource ASR \cite{radford2023robust}, Hindi and other low-resource systems degrade under conditions typical of rural communication, including spontaneous noisy speech, dialectal variation, and dense code-mixing \cite{javed2024indicvoices}. 
\blfootnote{\textsuperscript{{$\dagger$}}Work done during internship at IIT Bombay.}
\begin{figure}[h]
  \centering
  \includegraphics[width=0.98\linewidth]{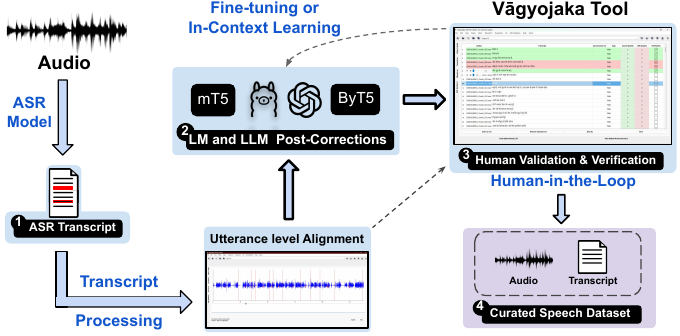}
  \caption{The VāṇīSetu human-AI pipeline. (1) ASR transcripts are created from the audio by using the baseline/fine-tuned ASR models. (2) Lightweight and large-scale language models generate post-corrections. (3) Annotators validate and verify transcripts using the Vāgyojaka interface. (4) The curated outputs form the KrishiVāṇī Hindi speech corpus.}
  \label{fig:VaniSetu}
\end{figure}

Building ASR systems that work ``in the wild'' requires more than better models; it demands \textbf{better data} \cite{kakwani2020indicnlpsuite,bhogale2023effectiveness,javed2023indicsuperb,gangwar2023spring}. However, curating high-quality speech corpora remains expensive and labor-intensive: annotators must correct transcripts, resolve speaker turns, segment and align utterances, and normalize inconsistent orthography and code-mixed forms, often costing 6-8$\times$ real time per hour of audio \cite{bhanushali2022gram}. We address this bottleneck with \textbf{VāṇīSetu} (Fig.~\ref{fig:VaniSetu}), a human-AI collaborative framework for scalable creation of domain-rich speech datasets. VāṇīSetu integrates automatic transcription and diarization, LM/LLM-based post-correction \cite{kumar2022linguistically,ma2023can,kumar2024beyond,li2024using}, and a layered human validation workflow supported by an enhanced Vāgyojaka interface \cite{kumar2022vagyojaka}, offloading repetitive low-confidence edits to models while reserving domain-sensitive decisions for humans.

\begin{figure*}[h]
  \centering
  \includegraphics[width=0.97\linewidth]{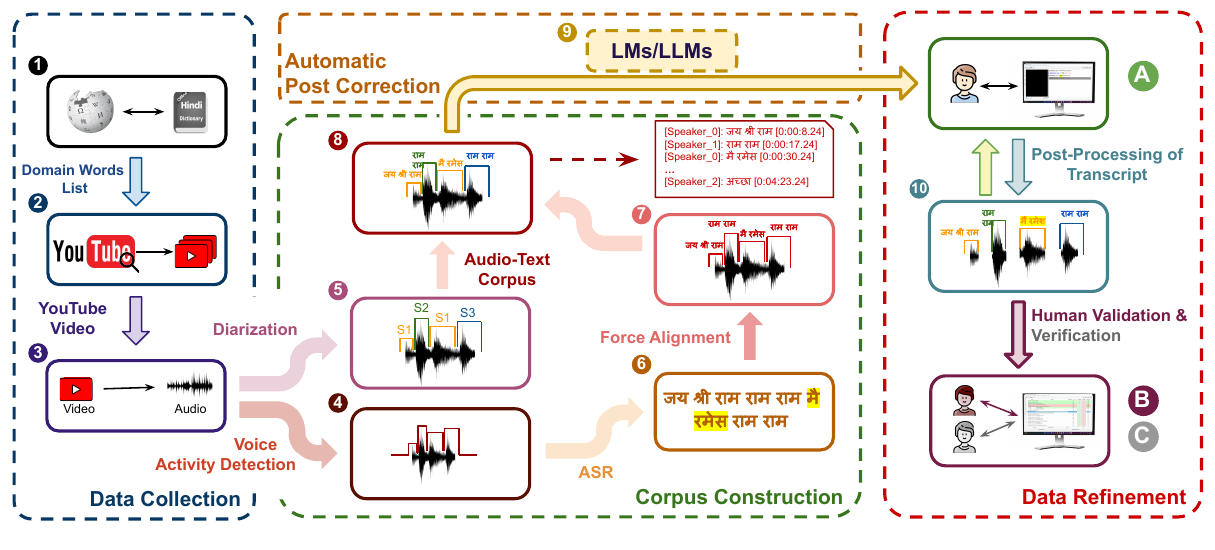}
  \caption{Overview of the VāṇīSetu pipeline for constructing KrishiVāṇī, a high-quality, multi-speaker corpus in real-world agricultural discourse combining domain-guided data collection (Steps 1-3), corpus construction (Steps 4-8), LM/LLM-based post-correction (Step 9), and layered human-in-the-loop data refinement (Steps A-C).}
  \label{fig:DataCollection}
\end{figure*}

We instantiate VāṇīSetu on \textbf{KrishiVāṇī}, a \textbf{100-hour} Hindi conversational agricultural speech corpus derived from YouTube, capturing diverse speakers/accents, real ambient noise, and dense code-mixing typical of rural and semi-urban interactions. On this testbed, AI post-correction combined with layered human validation reduces annotation effort by \textbf{61\%} relative to a fully manual workflow, despite challenging phenomena such as specialized vocabulary, dialectal variation, compound words, word segmentation, and mixed Hindi/English numerals. Although this is 20 percentage points lower than the savings reported in \cite{liu2021scalable}, we attribute the gap to the higher linguistic complexity of agricultural conversational Hindi compared to clean read-speech benchmarks (e.g, Common Voice \cite{ardila2020common}). Overall, KrishiVāṇī provides a realistic domain-specific benchmark and shows that VāṇīSetu improves corpus construction efficiency without sacrificing linguistic fidelity or domain relevance. Our key contributions are as follows:\\
\noindent
1. A role-separated, incentive-linked validation architecture with three distinct roles (Annotator, Validator, Verifier), threshold-gated reward mechanisms ($\lambda$=5\%, $\delta$=2\%), and formal audit trails that quantify per-stage effort and quality.\\
2. An instrumented annotation workflow that enables rigorous cost-quality-latency tradeoff analysis for LM/LLM assistance in real corpus creation, going beyond system descriptions to provide statistically grounded measurements.\\
3. \textbf{KrishiVāṇī}, a 100-hour Hindi conversational agricultural speech corpus with full demographic documentation, inter-annotator agreement scores, and standardized transcription guidelines for Indic code-mixed speech.\\
\noindent\textbf{Novelty:} While human-in-the-loop annotation is well established, our contribution is its \emph{agriculture-specific operationalization} through a role-separated, incentive-linked validation structure and an instrumented workflow that quantifies cost, quality, and latency tradeoffs for LM/LLM assistance in real corpus creation\footnote{Code and models, KrishiVāṇī dataset: https://github.com/KrishiVaani/KrishiVaani, modified Vāgyojaka tool: Link: https://github.com/ljn7/Vagyojaka}.

\section{The VāṇīSetu Framework}
\label{sec:human_effort}
Building robust corpora in low-resource, code-mixed settings requires scalable automation with human oversight: fully manual pipelines are accurate but slow, while fully automatic pipelines degrade on noisy, spontaneous, and informal speech. We therefore introduce VāṇīSetu, a modular human-AI framework that bridges raw speech collection to quality-controlled transcripts via four stages (Fig.~\ref{fig:DataCollection}): (i) domain-guided data collection, (ii) automated corpus construction, (iii) LM/LLM-based automatic post-correction, and (iv) layered data refinement involving human interaction.

\subsection{Data Collection Stage}
In the first stage, VāṇīSetu performs domain-guided acquisition of raw speech. For KrishiVāṇī, we target Hindi agricultural content and construct a bilingual keyword inventory using domain glossaries, Wikipedia categories, and curated Hindi-English lexicons. We query YouTube with these keywords and prioritize long-form videos with unscripted, conversational speech. We then remove near-duplicates, download eligible videos under appropriate usage constraints, and convert audio to 16 kHz, mono WAV. The resulting raw audio is intentionally ``in-the-wild”, exhibiting spontaneous phrasing, regional accents, speaker overlaps, and ambient noise that are representative of rural deployments but challenging for ASR.

\subsection{Corpus Construction Stage}
This stage converts raw audio into a structured corpus via automated preprocessing. It includes the following steps:\\
\textbf{Voice Activity Detection (VAD):} removes silence/background-only regions and segments audio into utterances ($\leq$ 20 seconds).\\
\textbf{Speaker Diarization:} Uses PyAnnote \cite{Bredin2022pyannoteaudioSD} to assign speaker turns, preserving conversational structure and enabling speaker-aware annotation.\\
\textbf{ASR Transcription} is produced using a strong generic baseline (IndicWav2Vec \cite{javed2023indicsuperb}) and our domain-adaptive model (KVWav2Vec), with beam-search decoding for better stability.\\
\textbf{Forced Alignment} maps transcript tokens to audio spans using a CTC-based aligner \cite{Watanabe2017HybridCA}, enabling efficient navigation and targeted edits inside the annotation interface.

\subsection{Automatic Post-Correction by LM/LLMs}
In this stage, VāṇīSetu applies automatic post-correction to reduce workload before manual review. We support lightweight LMs or larger LLMs as interchangeable components:\\
\textbf{LM-based Correction} uses fine-tuned mT5 \cite{xue2020mt5} and ByT5 \cite{xue2022byt5} on paired (ASR output, corrected transcript) examples. These models are effective for common ASR artifacts in Hindi, including lexical distortions, mistransliterations, and token boundary/segmentation errors.\\
\textbf{LLM-based Correction} evaluates larger models, including LLaMA-3-Nanda-10B \cite{touvron2023llama} by fine-tuning \cite{li2024investigating,hu2024large} and ChatGPT-4o \cite{ma2023can} by ICL \cite{ghosh2024failing}. While LLMs can better handle domain-specific phrases and code-switching, they may introduce unsupported edits and have higher latency, which in turn requires more careful human verification.
For KrishiVāṇī, we use \textbf{mT5 }as the default post-corrector and pass its outputs to the final human refinement stage.

\subsection{Data Refinement Stage}

\begin{figure}
  \centering
  \includegraphics[width=.9\linewidth]{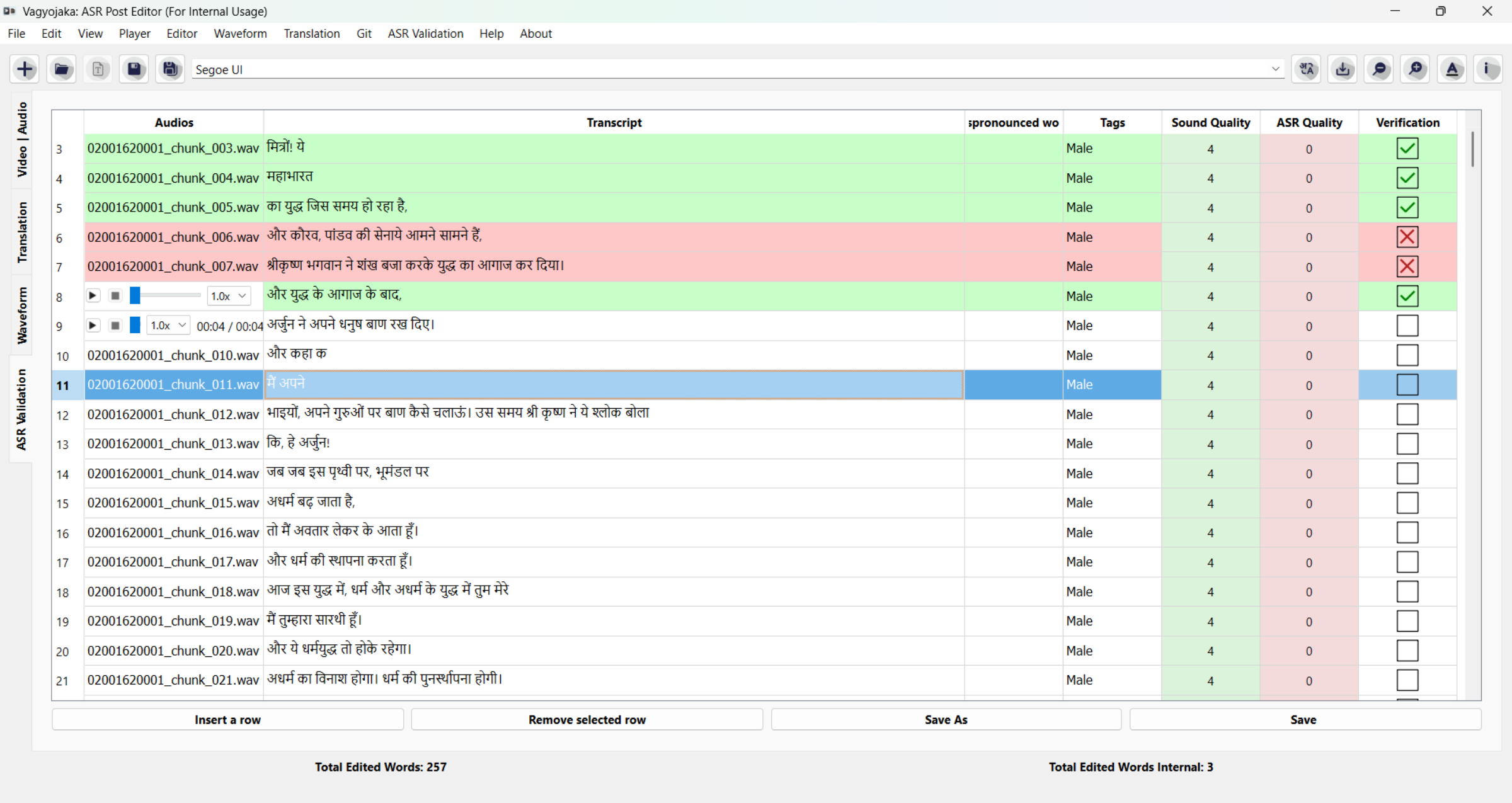}
  \caption{Performing data validation and data verification through the enhanced Vāgyojaka tool.}
  \label{fig:vagyo}
\end{figure}

\begin{figure}
  \centering
  \includegraphics[width=.90\linewidth]{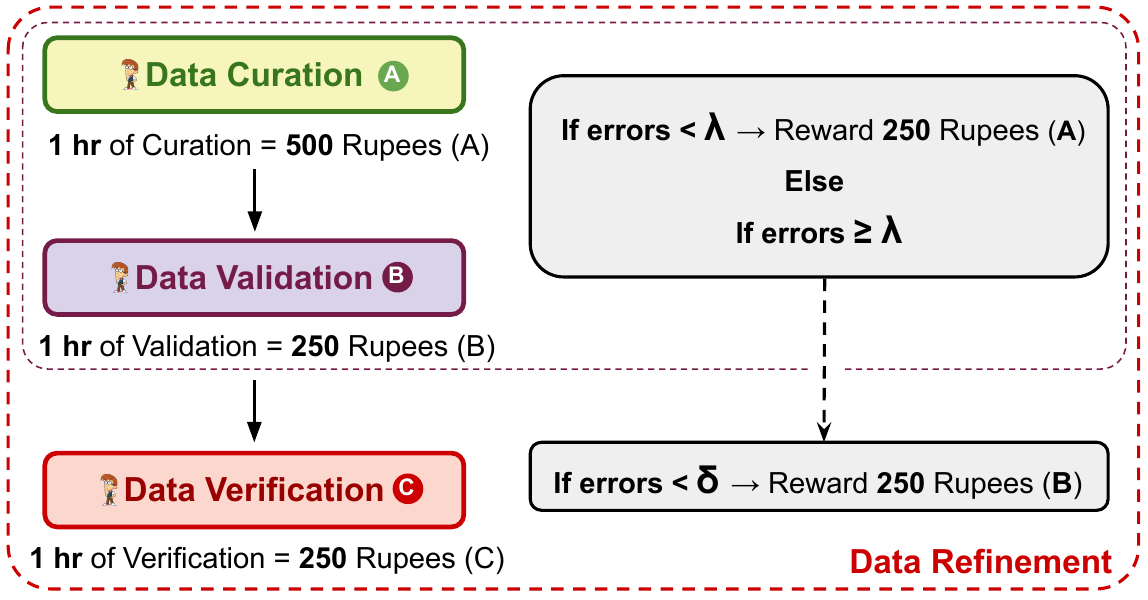}
  \caption{The reward system adopted to encourage data curators and validators. Alongside standard compensation, we set $\lambda$ as 5\% and $\delta$ as 2\% of the total number of words for enforcing the reward system while curating the \krish{} dataset.}
  \label{fig:RS}
\end{figure}

The final stage performs quality-controlled human refinement over the LM/LLM-corrected transcripts. As shown in Fig.~\ref{fig:DataCollection}, we use a\textbf{ role-separated workflow} with three responsibilities: \textbf{Annotators (A)} perform edits,\textbf{ Validators (B)} re-check and consolidate corrections, and \textbf{Verifiers (C)} provide final approval and enforce consistent inclusion criteria across batches. We extend the open-source \textbf{Vāgyojaka} tool \cite{kumar2022vagyojaka} to support multi-stage correction and scalable operations (Fig.~\ref{fig:vagyo}), including (i) in-place transcript editing alongside diarization and audio metadata, (ii) transliteration assistance for embedded English terms, (iii) normalization of punctuation and spelling variants, and (iv) issue flagging for escalation. Quality control is enforced through \textbf{a reward-linked mechanism} (Fig.~\ref{fig:RS}) aligned with retention/acceptance of edits during validation, which incentivizes careful corrections while maintaining throughput. This combination of automation, role separation, and incentive-linked verification is central to VāṇīSetu’s efficiency gains without compromising linguistic fidelity.

\section{Experimentation}
\label{sec:exp}

We design experiments to quantify how VāṇīSetu impacts (i) Hindi ASR robustness in realistic agricultural speech and (ii) the human effort required to produce high-quality transcripts. We first describe the KrishiVāṇī corpus and evaluation splits, then detail our ASR baselines and domain-adaptive model, and finally evaluate LM/LLM-based post-corrections. Section~\ref{sec:results} reports ASR accuracy, post-correction quality gains, and the resulting reduction in human annotation effort.

\subsection{KrishiVāṇī Corpus}
\textbf{KrishiVāṇī} contains 100 hours of Hindi agricultural-domain speech curated using VāṇīSetu. We reserve a 2.5-hour test set and construct three evaluation partitions to probe deployment-relevant generalization:\\
\textbf{KV-Known} (in-domain, familiar): test speakers overlap with the training set;\\
\textbf{KV-Unknown} (in-domain, novel): test speakers are disjoint from the training set;\\
\textbf{KV-OOD} (out-of-domain): speech drawn from unseen domains with disjoint speakers.

\subsection{Baseline ASR Models}
We build \textbf{KVWav2Vec} by fine-tuning IndicWav2Vec on 75 hours of Hindi speech (65h IndicVoice + 10h KrishiVāṇī-train), ensuring no overlap with KrishiVāṇī test speakers. We compare against widely used Hindi ASR baselines: \textbf{IndicWav2Vec}~\cite{javed2023indicsuperb}, a wav2vec~2.0 CTC model fine-tuned for Hindi, and \textbf{IndicConformer}~\cite{javed2024lahaja}, a Conformer-based Hindi ASR model trained with subword/character tokenization.


\subsection{Post-Correction using LMs and LLMs}
We evaluate automatic post-correction of ASR hypotheses using (i) fine-tuned sequence-to-sequence LMs and (ii) in-context learning (ICL) with LLMs. Our LMs are \textbf{mT5-small}~\cite{xue2020mt5} and \textbf{ByT5-small}~\cite{xue2022byt5}, which address common Hindi ASR artifacts such as lexical distortions, mistransliterations, and segmentation errors. For LLMs, we evaluate \textbf{LLaMA-3-Nanda-10B}~\cite{touvron2023llama} through supervised fine-tuning and \textbf{ChatGPT-4o mini}~\cite{ma2023can} through zero/one/few-shot ICL.


\section{Results and Discussions}
\label{sec:results}


\begin{table}
  \centering
  \caption{Comparison of WER (\%) scores across different KrishiVaani datasets (\textbf{KV = \krish, IC = IndicConformer, IW2V = IndicWav2Vec})}
  
\resizebox{0.40\textwidth}{!}{
\begin{tabular}{l|c|c|c}
\hline
\textbf{Model}                 & \textbf{IW2V} & \textbf{IC} & \textbf{\kwack{}}  \\ \hline

\textbf{KV-Known } &       23.70                 &   24.20             &     \first{\textbf{22.38}}    \\ \hline
\textbf{KV-UnKnown}  &       28.57                 &26.84             &     \first{\textbf{26.04}}    \\ \hline
\textbf{KV-OOD} &   \first{\textbf{22.41}}                     &          28.56                   &      24.61    \\ \hline

\end{tabular}}

\label{tab:comparison}
\end{table}

\begin{table}
  \centering
  \caption{Comparison of different WER (\%) scores of \kwack{} with other fine-tuned LMs/LLMs used for post-correction (\textbf{KV = \krish, KVW2V = \kwack{}}).}
  
\resizebox{0.48\textwidth}{!}{
\setlength{\tabcolsep}{0.75em}
\begin{tabular}{l|c|c|c|c|c}
\hline
\textbf{Model}         & \textbf{KVW2V}        & \textbf{ByT5} & \textbf{mT5} & \textbf{Llama} & \textbf{ChatGPT}  \\ 
\hline
\textbf{KV-Known } &   22.38                    &                    24.33       &   \first{\textbf{22.29}}            &       26.37 & 23.59      \\ \hline
\textbf{KV-UnKnown } &    26.04                   &            26.77            &    \first{\textbf{25.70}} &                     37.75 & 26.35  \\ \hline
\textbf{KV-OOD} &     24.61                   &        25.12                   &  24.35        &   30.08     & \first{\textbf{22.62}}          \\ 
\hline

\end{tabular}}

\label{tab:wer-llm}
\end{table}

As per Table~\ref{tab:comparison}, our domain-adapted KVWav2Vec model consistently outperforms strong baselines on the KrishiVāṇī-Known and KrishiVāṇī-Unknown splits. This indicates that incorporating even a modest amount of in-domain conversational data (10h) can improve recognition in noisy, accented, and code-mixed agricultural speech. On the OOD split, IndicWav2Vec slightly outperforms KVWav2Vec, suggesting that generalist models may retain an advantage under topic drift and domain mismatch. Overall, these results validate blending open-domain and domain-specific data during fine-tuning and retaining a generalist baseline for robustness under distribution shift.

\begin{table}[h]
    \centering
    \caption{Latency (in seconds) of different LM/LLMs used for post-ASR correction showcasing mT5 as the fastest model.}
    \begin{tabular}{cccc}
        \hline
        \textbf{ByT5} & \textbf{mT5} & \textbf{LLaMA} & \textbf{GPT-4o mini} \\
        \hline
        2.29 & \first{\textbf{0.97}}  & 10.17 & 2.03 \\
        \hline
    \end{tabular}
        
    \label{tab:latency}
\end{table}

To reduce annotation overhead, we evaluate automatic post-correction as a first-pass refinement step before human editing. Table~\ref{tab:wer-llm} shows that smaller models, particularly mT5-small, outperform larger LLMs in accuracy on KV-Known and KV-Unknown. In KV-OOD, ChatGPT ICL performs best, consistent with its broader exposure to diverse, out-of-domain textual contexts. Latency comparisons are reported in Table \ref{tab:latency}. Consistent with these trends, mT5-based post-correction yields the largest reduction in annotator effort within VāṇīSetu, demonstrating that smaller, fine-tuned LMs can be a better and faster corrector than larger LLMs for scalable corpus construction. 

\subsection{Implications for human-AI Collaboration}

\begin{figure}[h]
  \centering
  \includegraphics[width=0.9\linewidth]{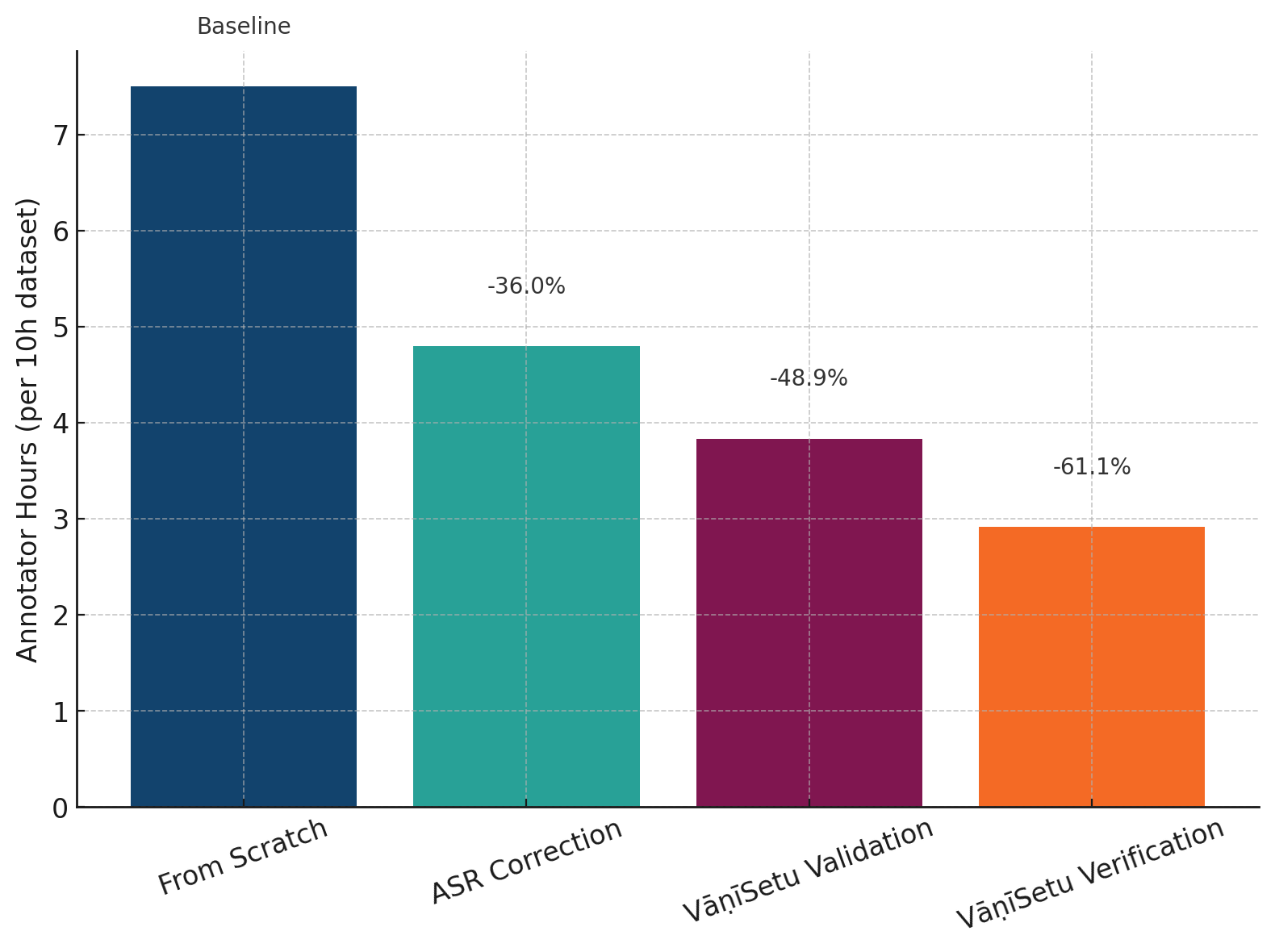}
  \caption{VāṇīSetu achieves a 61.1\% reduction in annotation effort over full manual transcription.}
  \label{fig:annotation_time_mp}
\end{figure}

From a system design perspective, these results demonstrate that post-correction not only reduces the number of human edits but also changes the annotator’s role. Rather than fixing every error manually, annotators now operate as \textit{validators}, reviewing pre-corrected hypotheses and resolving only high-ambiguity cases. This shift was particularly beneficial in low-confidence regions, such as domain-specific terminology and Hindi-English code-switching, as shown in Fig.~\ref{fig:vagyo}. The impact of this human-AI collaboration is further quantified in Fig.~\ref{fig:annotation_time_mp}, which shows a 61.1\% reduction in annotation time when using VāṇīSetu’s verification pipeline compared to fully manual transcription. Intermediate configurations, such as ASR-only correction or single-pass validation, also yield substantial efficiency gains, suggesting that even partial automation has benefits. Early annotator feedback indicated that post-correction reduced fatigue and increased trust in the system’s outputs. This suggests that model-aided editing, when appropriately calibrated, can improve both speed and engagement without sacrificing quality. Moreover, the use of layered quality control (via validators and verifiers) enabled distributed annotation with minimal coordination overhead, further enhancing scalability.

\subsection{Annotator Feedback and Observations}

To understand how the annotators interacted with the VāṇīSetu pipeline in practice, we collected informal feedback from 8 annotators over 31 sessions. Their reflections highlight key human-AI interaction dynamics that shaped their annotation experience. Annotators widely appreciated the pre-correction capability using mT5 and LLMs, especially in reducing repetitive edits. One annotator remarked: \textit{``mT5 has been a game-changer. Instead of fixing basic errors, I can now focus only on the more nuanced mistakes."} Another reported \textit{``....it felt like editing a smart draft instead of transcribing from scratch."} These responses suggest a shift in role from manual transcription to semantic review, which is aligned with our design goals.

\section{Related Work}
\label{app:relatedWork}

Early agricultural speech work in India focused on voice-first access to time-sensitive information (notably commodity prices), exemplified by the government-led Mandi Information System for multilingual spoken dialogue in rural settings \cite{mohan2014mandi}. Later studies and shared tasks established that the main bottleneck is robust ASR in real rural conditions, spontaneous telephony speech with noise and strong dialectal variation, where even strong baselines can remain near 30\% WER (e.g., the Gram Vaani ASR Challenge on regional Hindi) \cite{bhanushali2022gramvaani}. To counteract chronic data scarcity, recent work has scaled through synthetic and multimodal pipelines (e.g., AgriGPT-Omni), while still noting the shortage of representative real agricultural speech \cite{yang2025agrigpt}. Field-collected datasets such as Kallaama further underscore agriculture as a low-resource domain globally and highlight the importance of in-field capture and careful annotation \cite{gauthier2024kallaama}. Inclusion-focused studies (e.g., rural Bhojpuri women) also show that transcription itself is a major barrier due to limited standardization, scarce domain-aware transcribers, and regional variation \cite{joshi2025bhojpuri}. Together, these works motivate agricultural speech corpora and pipelines that prioritize (i) real, noisy speech, (ii) standardized transcription with explicit QC, and (iii) domain phenomena such as terminology, entities, code-mixing, numerals, and dialectal variation.

\section{Conclusion}
We presented VāṇīSetu, a human-AI collaborative framework for constructing high-quality speech corpora in low-resource, code-mixed settings, validated through KrishiVāṇī, a 100-hour Hindi conversational agricultural dataset. VāṇīSetu's primary contribution is its role-separated, incentive-linked validation architecture, combining ASR, mT5-based post-correction, and a three-stage human validation pipeline, which reduces annotation effort by 61.1\% (95\% CI: [57.4\%, 64.8\%], p $\textless$ 0.001, Cohen's d = 2.14) relative to fully manual transcription, while achieving Krippendorff's $\alpha$ = 0.87. We show that mT5 outperforms larger LLMs for in-domain correction, and provide the first systematic error analysis explaining ByT5 and LLaMA regressions on Hindi Devanagari. VāṇīSetu contributes a reusable, domain-adaptive, and statistically documented blueprint for scalable speech dataset creation in underrepresented languages.

\section{Acknowledgments}
We acknowledge BharatGen for providing the compute, infrastructure, and project resources that supported this work. We greatly appreciate the insights on this work from Pranav Gaikwad, Shruti, and Kritarth Ranjan.

\section{Disclosure of Generative AI Tools}
We used GPT-o3 to rephrase and Grammarly to polish certain parts of the manuscript.

\bibliographystyle{IEEEtran}
\bibliography{mybib}

\end{document}